\documentclass[english,12pt,a4paper]{article}
\usepackage{authblk}
\usepackage[text={17.0cm,23.7cm}]{geometry}
\usepackage[T1]{fontenc}
\usepackage[utf8]{inputenc}
\usepackage[english]{babel} 
\usepackage{hyperref}
\usepackage{graphicx}
\usepackage{amsmath}
\usepackage{amssymb}
\usepackage[dvipsnames]{xcolor}
\usepackage{yfonts}
\usepackage[mathscr]{euscript}
\usepackage{float}
\usepackage{csquotes}
\usepackage[normalem]{ulem} 
\usepackage{verbatim}
\usepackage{biblatex}
\usepackage{bm} 
\usepackage{bbold} 
\usepackage{relsize}
\usepackage{caption}
\usepackage{subcaption}
\usepackage{pifont}
\RequirePackage{fix-cm}

	\title{\vspace{-2cm}
		\vspace{0.6cm}
	\textbf{A Renormalizable Link Between Dark Matter and the Quark–Antiquark Asymmetry}\\[8mm]}
    
\begin{document}
\author[1]{Mar Císcar-Monsalvatje} 
\author[1]{Alejandro Ibarra}
\author[2]{J\'{e}r\^{o}me~Vandecasteele}

\affil[1]{\normalsize\textit{Technical University of Munich, TUM School of Natural Sciences, Physics Department, 85748 Garching, Germany}}
\affil[2]{\normalsize\textit{Fakult\"at für Physik, Universit\"at Bielefeld, 33501 Bielefeld, Germany}}

\date{}

\maketitle

\begin{abstract}
We construct a renormalizable model in which the observed quark-antiquark asymmetry of the Universe is generated without the Sakharov's condition of baryon number violation. The model extends the Standard Model by a complex scalar and a Dirac fermion, both singlets under the Standard Model gauge group and carrying baryon number. A particle-antiparticle asymmetry is generated in the dark sector through the out-of-equilibrium, baryon conserving but CP-violating decays of heavy Majorana fermions. This asymmetry is subsequently transferred to the visible sector through neutron portal interactions. The model also predicts a dark matter candidate whose stability is ensured by the baryon number conservation, thereby establishing a connection between the quark-antiquark asymmetry, the existence of dark matter, and the stability of the proton. We further investigate the collider signatures of the model, focusing on the production of the colored scalar mediator responsible for the neutron portal interaction.
\end{abstract}

\section{Introduction}
\label{sec:intro}

The origin of the matter-antimatter asymmetry of the Universe remains one of the open questions in particle physics and cosmology. The observed excess of nucleons over antinucleons is usually explained through baryon number violating processes in the early Universe, in accordance to the renowned Sakharov conditions~\cite{Sakharov:1967dj}, which generate an excess of baryons over antibaryons in the Universe. However, observations only establish that there is an excess of baryons in the visible sector, or more exactly a quark-antiquark asymmetry. If dark matter carries baryon number, it could compensate for the visible baryon asymmetry, so that the total $B-L$ charge of the Universe remains zero. This possibility is particularly interesting in view of the intriguing coincidence between the abundances of dark matter and visible matter~\cite{Planck:2018vyg}, which suggests that they may have a common origin, as in asymmetric dark matter scenarios~\cite{Kaplan:2009ag,Petraki:2013wwa}.

In Ref.~\cite{Ciscar-Monsalvatje:2023zkk}, we presented a framework in which a quark-antiquark asymmetry can be generated without introducing new sources of baryon-number violation, beyond the nonperturbative electroweak processes already present in the Standard Model~\cite{tHooft:1976rip,Kuzmin:1985mm}. This contrasts with conventional baryogenesis scenarios, which typically require additional baryon-number-violating interactions. We argued that, if dark matter particles carry baryon number, a quark-antiquark asymmetry could arise provided that three conditions are satisfied: C and CP are violated in the dark sector, allowing the generation of a particle-antiparticle asymmetry; a portal connects the dark and visible sectors, allowing the asymmetry to be transferred to Standard Model particles; and the processes responsible for generating the asymmetry occur out of thermal equilibrium, preventing its washout by inverse reactions.

Concretely, we considered an extension of the Standard Model containing a complex scalar $\chi$ and a Dirac fermion $N$, both singlets under the Standard Model gauge group and carrying baryon number. The symmetries allow a Higgs portal interaction of the form $|\chi|^2|H|^2$, as well as a neutron portal interaction of the form $\frac{1}{\Lambda_n^2}
\left(\bar N d_R\,\overline{u_R^c}d_R+\mathrm{h.c.}\right)$. If an initial asymmetry between $N$ and $\bar N$ exists, it can be transferred to the quark sector through the neutron portal. Since $B-L$ is conserved, this asymmetry must be compensated by an opposite $B-L$ asymmetry carried by $\chi$ and $\chi^*$. Furthermore, the absence of perturbative baryon-number-violating interactions and Lorentz invariance prevent the decay of the scalar $\chi$, provided it is the lightest bosonic state carrying its baryon number. If the symmetric component efficiently annihilates, the remaining population of $\chi$ or $\chi^*$ constitutes a stable dark matter candidate. This framework therefore offers an intriguing connection between the stability of the proton and that of dark matter, as well as between their relic abundances.

The analysis of Ref. \cite{Ciscar-Monsalvatje:2023zkk} was based on an effective field theory, leaving open the origin of the initial asymmetries and the ultraviolet realization of the neutron portal. In this work, we investigate renormalizable models that address these questions. First, we study in Section \ref{sec:asymmetry} the generation of the dark-sector asymmetries through the CP-violating decays of heavy Majorana fermions. We solve the relevant Boltzmann equations, including washout processes, and identify the regions of parameter space that reproduce the observed baryon asymmetry. Then, in Section \ref{sec:portal}, we present a renormalizable completion of the neutron portal through a colored scalar mediator and discuss its signatures at hadron colliders. Finally, in Secion \ref{sec:conclusions} we present our conclusions. 

\section{Dynamical generation of the quark-antiquark asymmetry}
\label{sec:asymmetry}

We consider a hidden sector containing a complex scalar $\chi$ and a Dirac fermion $N$, both singlets under the Standard Model gauge group, with masses $m_\chi$ and $m_N$ respectively. We assume that these fields transform under an exactly conserved $U(1)_{B-L}$ symmetry, with charges $-1$ and $+1$ respectively. The Lagrangian contains interaction terms among the dark sector particles, which we describe via dimension-5 effective operators of the form 
\begin{align}
\label{eq:LagInter}
\mathcal{L}\supset  \frac{1}{\Lambda_0}\chi\chi^* \overline{N} N+\frac{1}{\Lambda_2}\left(\chi \chi \overline{N^c}N +\, h.c.\right),
\end{align}
where the superscript $c$ denotes charge conjugation, and $\Lambda_0$ and $\Lambda_2$ are the suppression scales of the two operators. The first operator conserves the fermion-number current, while the second changes the fermionic charge by two units, compensated by the two scalar fields. Both operators conserve total $B-L$. Further, the gauge symmetry and the $B-L$ symmetry allow interaction terms between the dark sector and the visible sector of the form 
\begin{align}
\label{eq:LagNeutronPortal}
\mathcal{L}\supset \lambda_{\chi H}|\chi|^2 |H|^2+ \frac{1}{\Lambda_n^2}\left(\bar{N} d_R \, \overline{u_R^c} d_R+\, h.c\right),
\end{align}
with $H$ the Standard Model Higgs doublet, and $u_R$ and $d_R$ the right-handed up and down quarks. These two terms respectively correspond to a Higgs portal interaction and to a neutron portal interaction \cite{Davoudiasl:2010am, Fornal:2018eol, Fornal:2023wji}. Portals involving heavier generation quarks are also possible, but will not be discussed in what follows for simplicity. 

In order to generate dynamically particle-antiparticle asymmetries in the dark sector, we further introduce two Majorana fermions $\Psi_i$, $i=1,2$, with masses $M_2>M_1\gg m_N,m_\chi$ and vanishing $B-L$ charge. Their interactions with the complex scalar dark matter candidate $\chi$ and the Dirac fermion $N$ are described by
\begin{equation}\label{eq:majorana}
{\cal L}_{\rm int}\supset -\sum_{i=1,2}\left(\lambda_i\overline\Psi_i N\chi+\mathrm{h.c.}\right),
\end{equation}
which preserve $B-L$. Upon integrating out the heavy Majorana fermions, one generates the operator in Eq.~\eqref{eq:LagInter} inversely proportional to $\Lambda_2$, with
\begin{align}
\frac{1}{\Lambda_2}=-\Big(\frac{\lambda_1^2}{M_1}+\frac{\lambda_2^2}{M_2}\Big).
\end{align}
The neutron-portal operator, proportional to $\Lambda_n^{-2}$, is completed by a colored scalar in Sec.~\ref{sec:portal}. A simple renormalizable origin of the operator proportional to $\Lambda_0^{-1}$ is the exchange of a heavy real singlet scalar $S$, with interactions $\mathcal L\supset-\mu_\chi S|\chi|^2-y_{SN}S\bar NN$ and mass $M_S$. At energies below $M_S$, one obtains $\Lambda_0^{-1}=\mu_\chi y_{SN}/M_S^2$ at tree level, up to the sign convention for the effective operator. This additional interaction provides a possible mechanism for depleting the symmetric component without violating $B-L$.

The decays $\Psi_i\to N\chi$ and $\Psi_i\to\bar N\chi^*$ can generate particle-antiparticle asymmetries in the dark sector. The CP asymmetry in the decays of $\Psi_i$ is defined as
\begin{equation}
\epsilon_i\equiv\frac{\Gamma(\Psi_i\to N\chi)-\Gamma(\Psi_i\to\bar N\chi^*)}{\Gamma(\Psi_i\to N\chi)+\Gamma(\Psi_i\to\bar N\chi^*)}.
\end{equation}
For $m_N,m_\chi\ll M_i$, each partial decay width at tree level is $|\lambda_i|^2M_i/(16\pi)$, and $\epsilon_i$ vanishes.  At one loop, the interference with vertex and self-energy corrections give, for the non-chiral interaction in Eq.~(\ref{eq:majorana}), 
\begin{equation}
\epsilon_i=\frac{1}{8\pi|\lambda_i|^2}\sum_{j\ne i}{\rm Im}[(\lambda_j^*\lambda_i)^2]\left[f\!\left(\frac{M_j^2}{M_i^2}\right)+\frac{1}{2}g\!\left(\frac{M_j^2}{M_i^2}\right)\right],
\end{equation}
with
\begin{equation*}
f(x)=\sqrt{x}\left[1-(1+\sqrt{x}+x)\ln\left(1+\frac{1}{x}\right)\right]+1,\qquad g(x)=\frac{\sqrt{x}+1}{1-x}.
\end{equation*}
which differs from the well known result for a chiral interaction \cite{Liu:1993tg,Covi:1996wh}.
Thus, the generation of the CP asymmetry requires at least two Majorana states and a nonzero relative phase between $\lambda_1$ and $\lambda_2$. In the hierarchical limit $M_2\gg M_1$,
\begin{align}
\epsilon_1&\simeq-\frac{1}{8\pi}\frac{{\rm Im}[(\lambda_2^*\lambda_1)^2]}{|\lambda_1|^2}\frac{M_1}{M_2}\nonumber \\
\epsilon_2&\simeq\frac{1}{8\pi}\frac{{\rm Im}[(\lambda_1^*\lambda_2)^2]}{|\lambda_2|^2}\left[\frac{3}{2}+\frac{M_1}{M_2}\left(\frac{3}{2}-\ln\frac{M_2^2}{M_1^2}\right)\right].
\end{align}
Notice that, unlike $\epsilon_1$, the asymmetry $\epsilon_2$ is not suppressed by $M_1/M_2$. The decays thus generate equal particle-antiparticle asymmetries in the $N$ and $\chi$ sectors, consistent with $B-L$ conservation, since the two decay products carry opposite $B-L$ charges.

To describe the evolution of the abundances of the hidden sector particles and antiparticles,  it is convenient to introduce the yields, $Y_i=n_i/\mathfrak{s}$, with $\mathfrak{s}$ the entropy density, and the parameter $x=M_1/T$. Further, for those species in complex representations, it is convenient to work with the asymmetries and the total yields, rather than with the yields of the particles and antiparticles. Concretely, we define for the asymmetries $Y_{\Delta\chi}=Y_\chi-Y_{\chi^*}$ and $Y_{\Delta N}=Y_N-Y_{\bar N}$, while for the total yields 
$Y_{\chi}^{\rm tot}=Y_\chi+Y_{\chi^*}$, $Y_{ N}^{\rm tot}=Y_N+Y_{\bar N}$. 

The Boltzmann equation describing the evolution of the Majorana fermions $\Psi_i$ reads:
\begin{equation}
\label{eq:BE-Psi}
\begin{aligned}
\frac{dY_{\Psi_i}}{dx}
&= -\frac{x}{H(1)}\langle\Gamma_{\Psi_i}\rangle\left(Y_{\Psi_i}-Y_{\Psi_i}^{\mathrm{eq}}\frac{Y_\chi^{\mathrm{tot}}}{2Y_\chi^{\mathrm{eq}}}\right)\\
&\quad -\frac{x\mathfrak{s}}{H(1)}
\begin{aligned}[t]
&\Bigg[2\langle\sigma v\rangle_{\Psi_i\Psi_i\to\chi\chi^*}\left(Y_{\Psi_i}^2-\frac{(Y_{\Psi_i}^{\mathrm{eq}})^2}{Y_\chi^{\mathrm{eq}}Y_{\chi^*}^{\mathrm{eq}}}Y_\chi Y_{\chi^*}\right)
\\
&+2\langle\sigma v\rangle_{\Psi_i\Psi_i\to N\bar N}\left(
Y_{\Psi_i}^2-\frac{(Y_{\Psi_i}^{\mathrm{eq}})^2}{Y_N^{\mathrm{eq}}Y_{\bar N}^{\mathrm{eq}}}Y_NY_{\bar N}\right)\Bigg].
\end{aligned}
\end{aligned}
\end{equation}
where the superindex ``eq'' indicates the equilibrium yield of that particle species and $H(1)$ is the Hubble expansion rate at $T=M_1$. Further $\langle \Gamma\rangle$ and $\langle \sigma v\rangle$ denote the thermally averaged decay rate and cross-section, respectively, defined as~\cite{Gondolo:1990dk}
\begin{align}
\langle\Gamma_i\rangle
&=\Gamma_i\frac{K_1(m_i/T)}{K_2(m_i/T)},
\label{eq:thermal_decay}
\\
\langle\sigma v\rangle_{ab\to cd}
&=\frac{1}{8m_a^2m_b^2 T K_2(m_a/T)K_2(m_b/T)}\int_{(m_a+m_b)^2}^{\infty}ds\,\frac{\lambda(s,m_a^2,m_b^2)}{\sqrt{s}}\,\sigma_{ab\to cd}(s)K_1\left(\frac{\sqrt{s}}{T}\right),
\label{eq:thermal_cross_section}
\end{align}
with $K_1(x)$ and $K_2(x)$ the modified Bessel functions of the second kind of orders 1 and 2, respectively, and $\lambda(x,y,z)=x^2+y^2+z^2-2xy-2xz-2yz$ the K\"all\'en function. The relevant decay rates and cross-section at zero temperature are:
\begin{align}
\Gamma_{\Psi_i}&=\frac{|\lambda_i|^2}{8\pi} M_i ,\nonumber \\
\sigma_{\Psi_i\Psi_i\to\chi\chi^*}
&\simeq \frac{|\lambda_i|^4 v}{16\pi M_i^2},
\nonumber\\
\sigma_{\Psi_i\Psi_i\to N\bar N}
&\simeq \frac{|\lambda_i|^4}{8\pi M_i^2 v},
\end{align}
where the cross-sections have been approximated in the limit of small relative velocity. 

Further, the yields for the asymmetries and total yields of $\chi$ and $N$ are:
\begin{equation}
\label{eq:BE-delta-chi}
\begin{aligned}
\frac{dY_{\Delta\chi}}{dx}
&=
\frac{x}{H(1)}\sum_{i=1}^2\langle\Gamma\rangle_D^{\mathrm{tot},i}\left[\epsilon_i\left(Y_{\Psi_i}-Y_{\Psi_i}^{\mathrm{eq}}\frac{Y_\chi^{\mathrm{tot}}}{2Y_\chi^{\mathrm{eq}}}\right)-\frac12Y_{\Psi_i}^{\mathrm{eq}}\frac{Y_{\Delta\chi}}{Y_\chi^{\mathrm{eq}}}
\right]
\\
&\quad-\frac{x\mathfrak{s}}{H(1)}
\begin{aligned}[t]
&\Bigg[
2\langle\sigma v\rangle_{\chi\chi\to\bar N\bar N}
\Big(Y_\chi^2-Y_{\chi^*}^2+P\big(Y_N^2-Y_{\bar N}^2\big)\Big)
\\
&
+2\langle\sigma v\rangle_{\chi N\to\chi^*\bar N}\Bigl(Y_\chi Y_N-Y_{\chi^*}Y_{\bar N}\Bigr)\Bigg].
\end{aligned}
\end{aligned}
\end{equation}
\begin{equation}
\label{eq:BE-delta-N}
\begin{aligned}
\frac{dY_{\Delta N}}{dx}
&=
\frac{x}{H(1)}\sum_{i=1}^2
\langle\Gamma\rangle_D^{\mathrm{tot},i}
\left[
\epsilon_i\left(
Y_{\Psi_i}-Y_{\Psi_i}^{\mathrm{eq}}
\frac{Y_\chi^{\mathrm{tot}}}{2Y_\chi^{\mathrm{eq}}}
\right)
-\frac12Y_{\Psi_i}^{\mathrm{eq}}
\frac{Y_{\Delta\chi}}{Y_\chi^{\mathrm{eq}}}
\right]
\\
&\quad-\frac{x\mathfrak{s}}{H(1)}
\begin{aligned}[t]
&\Bigg[2\langle\sigma v\rangle_{\chi\chi\to\bar N\bar N}\Big(Y_\chi^2-Y_{\chi^*}^2+P\big(Y_N^2-Y_{\bar N}^2\big)\Big)
\\
&
+2\langle\sigma v\rangle_{\chi N\to\chi^*\bar N}\Big(Y_\chi Y_N-Y_{\chi^*}Y_{\bar N}\Big)
\\
&
+\langle\sigma v\rangle_{N\bar d\to ud}
\Big(Y_NY_{\bar d}^{\mathrm{eq}}-Y_{\bar N}Y_d^{\mathrm{eq}}-Y_N^{\mathrm{eq}}Y_{\bar d}^{\mathrm{eq}}+Y_{\bar N}^{\mathrm{eq}}Y_d^{\mathrm{eq}}\Big)
\\
&
+\langle\sigma v\rangle_{N\bar u\to dd}\Big(Y_NY_{\bar u}^{\mathrm{eq}}-Y_{\bar N}Y_u^{\mathrm{eq}}-Y_N^{\mathrm{eq}}Y_{\bar u}^{\mathrm{eq}}+Y_{\bar N}^{\mathrm{eq}}Y_u^{\mathrm{eq}}\Big)
\\
&
+\frac{\langle\Gamma_N\rangle}{\mathfrak{s}}\Big(Y_N-Y_{\bar N}-Y_N^{\mathrm{eq}}+Y_{\bar N}^{\mathrm{eq}}\Big)\Bigg].
\end{aligned}
\end{aligned}
\end{equation}

\begin{equation}
\label{eq:BE-total-chi}
\begin{aligned}
\frac{dY_\chi^{\mathrm{tot}}}{dx}
&=
\frac{x}{H(1)}\sum_{i=1}^2\langle\Gamma\rangle_D^{\mathrm{tot},i}\left(Y_{\Psi_i}-Y_{\Psi_i}^{\mathrm{eq}}\frac{Y_\chi^{\mathrm{tot}}}{2Y_\chi^{\mathrm{eq}}}\right)
\\
&\quad-\frac{x\mathfrak{s}}{H(1)}
\begin{aligned}[t]
&\Bigg[-2\sum_{i=1}^2
\langle\sigma v\rangle_{\Psi_i\Psi_i\to\chi\chi^*}
\left(Y_{\Psi_i}^2-\frac{(Y_{\Psi_i}^{\mathrm{eq}})^2}{Y_\chi^{\mathrm{eq}}Y_{\chi^*}^{\mathrm{eq}}}Y_\chi Y_{\chi^*}\right)
\\
&
+2\langle\sigma v\rangle_{\chi\chi^*\to N\bar N}
\Big(Y_\chi Y_{\chi^*}-P Y_NY_{\bar N}\Big)
\\
&
+2\langle\sigma v\rangle_{\chi\chi\to\bar N\bar N}\Big(Y_\chi^2+Y_{\chi^*}^2-P\big(Y_N^2+Y_{\bar N}^2\big)\Big)\Bigg].
\end{aligned}
\end{aligned}
\end{equation}

\begin{equation}
\label{eq:BE-total-N}
\begin{aligned}
\frac{dY_N^{\mathrm{tot}}}{dx}
&=
\frac{x}{H(1)}\sum_{i=1}^2\langle\Gamma\rangle_D^{\mathrm{tot},i}\left(Y_{\Psi_i}-Y_{\Psi_i}^{\mathrm{eq}}\frac{Y_\chi^{\mathrm{tot}}}{2Y_\chi^{\mathrm{eq}}}\right)
\\
&\quad-\frac{x\mathfrak{s}}{H(1)}
\begin{aligned}[t]
&\Bigg[-2\sum_{i=1}^2\langle\sigma v\rangle_{\Psi_i\Psi_i\to N\bar N}\left(Y_{\Psi_i}^2-\frac{(Y_{\Psi_i}^{\mathrm{eq}})^2}{Y_N^{\mathrm{eq}}Y_{\bar N}^{\mathrm{eq}}}Y_NY_{\bar N}\right)
\\
&
-2\langle\sigma v\rangle_{\chi\chi^*\to N\bar N}\Big(Y_\chi Y_{\chi^*}-P Y_NY_{\bar N}\Big)
\\
&
-2\langle\sigma v\rangle_{\chi\chi\to\bar N\bar N}\Big(Y_\chi^2+Y_{\chi^*}^2-P\big(Y_N^2+Y_{\bar N}^2\big)\Big)
\\
&
+\langle\sigma v\rangle_{N\bar d\to ud}\Big(Y_NY_{\bar d}^{\mathrm{eq}}+Y_{\bar N}Y_d^{\mathrm{eq}}-Y_N^{\mathrm{eq}}Y_{\bar d}^{\mathrm{eq}}-Y_{\bar N}^{\mathrm{eq}}Y_d^{\mathrm{eq}}\Big)
\\
&
+\langle\sigma v\rangle_{N\bar u\to dd}\Big(Y_NY_{\bar u}^{\mathrm{eq}}+Y_{\bar N}Y_u^{\mathrm{eq}}-Y_N^{\mathrm{eq}}Y_{\bar u}^{\mathrm{eq}}-Y_{\bar N}^{\mathrm{eq}}Y_u^{\mathrm{eq}}\Big)
\\
&
+\frac{\langle\Gamma_N\rangle}{\mathfrak{s}}\Big(Y_N+Y_{\bar N}-Y_N^{\mathrm{eq}}-Y_{\bar N}^{\mathrm{eq}}\Big)\Bigg].
\end{aligned}
\end{aligned}
\end{equation}
where the function $P$ is defined as
\begin{equation}
P \equiv
\frac{Y_\chi^{\rm eq}Y_{\chi^*}^{\rm eq}}{Y_N^{\rm eq}Y_{\bar N}^{\rm eq}}=\left(\frac{Y_\chi^{\rm eq}}{Y_N^{\rm eq}}\right)^2=\left(\frac{g_\chi}{g_N}\right)^2\left(\frac{m_\chi}{m_N}\right)^4\left[\frac{K_2(m_\chi/T)}{K_2(m_N/T)}\right]^2,
\label{eq:P}
\end{equation}
which ensures detailed balance in reactions like $\chi\chi^*\leftrightarrow N\bar N$. Here $g_\chi=1$ and $g_N=2$ denote the internal degrees of freedom of each particle. The relevant cross-sections are in this case:
\begin{align}
\sigma_{NN\to\chi^*\chi^*}=\sigma_{\bar N\bar N\to\chi\chi}&
\simeq \frac{1}{8\pi}\left|\frac{\lambda_1^2}{M_1}+\frac{\lambda_2^2}{M_2}\right|^2,\nonumber \\
\sigma_{\chi N\to\chi^*\bar N}
&\simeq \frac{1}{2\pi}\left|\frac{\lambda_1^2}{M_1}+\frac{\lambda_2^2}{M_2}\right|^2,\nonumber \\
\sigma_{\chi\chi^*\to N\bar N}
&=
\frac{(s-4m_N^2)^{3/2}}
{8\pi s\sqrt{s-4m_\chi^2}\,\Lambda_0^2},\nonumber \\
\sigma_{N\bar d\to ud}=\sigma_{\bar N d\to\bar u\bar d}
&=
\frac{m_N^2+14s}{192\pi\Lambda_n^4},\nonumber \\
\sigma_{N\bar u\to dd}=\sigma_{\bar N u\to\bar d\bar d}
&=\frac{2m_N^2+s}{192\pi\Lambda_n^4},\nonumber \\
\Gamma_{N\to udd}=\Gamma_{\bar N\to\bar u\bar d\bar d}
&=
\frac{m_N^5}{768\pi^3\Lambda_n^4}.
\end{align}

Additionally, we also write the Boltzmann equation for the asymmetries in the visible
sector, affected by the scatterings and decays mediated by the neutron portal. The
asymmetry between the total number of quarks and antiquarks, $Y_{\Delta q}=\sum_i Y_{\Delta q_i}$ evolves as:
\begin{equation}
\label{eq:BE-visible}
\begin{aligned}
\frac{dY_{\Delta q}}{dx}
&=
c\,\frac{3\lambda}{x^2}
\begin{aligned}[t]
&\Biggl[
\frac{\langle\Gamma_N\rangle}{\mathfrak{s}}\Big(Y_N-Y_{\bar N}-Y_N^{\mathrm{eq}}+Y_{\bar N}^{\mathrm{eq}}\Big)
\\
&
+\langle\sigma v\rangle_{N\bar d\to ud}\Big(Y_NY_{\bar d}^{\mathrm{eq}}-Y_{\bar N}Y_d^{\mathrm{eq}}-Y_N^{\mathrm{eq}}Y_{\bar d}^{\mathrm{eq}}+Y_{\bar N}^{\mathrm{eq}}Y_d^{\mathrm{eq}}\Big)
\\
&
+\langle\sigma v\rangle_{N\bar u\to dd}\Bigl(Y_NY_{\bar u}^{\mathrm{eq}}-Y_{\bar N}Y_u^{\mathrm{eq}}-Y_N^{\mathrm{eq}}Y_{\bar u}^{\mathrm{eq}}+Y_{\bar N}^{\mathrm{eq}}Y_u^{\mathrm{eq}}\Big)\Bigg].
\end{aligned}
\end{aligned}
\end{equation}
Here $\lambda\equiv \mathfrak{s}(M_1)/H(M_1)$, so that $\lambda/x^2=x\mathfrak{s}(T)/H(M_1)$ when the effective entropy degrees of freedom are taken constant. The constant $c$ quantifies the efficiency of the conversion of the baryon asymmetry stored in the left-handed quarks into a lepton asymmetry stored in the left-handed leptons via sphaleron processes.  If the asymmetry in the dark sector is generated at temperatures above $\sim 130$ GeV, before sphalerons drop out of 
thermal equilibrium~\cite{DOnofrio:2014rug}, then $c = 12/37$ \cite{Harvey:1990qw}. The asymmetry between the total number of leptons and antileptons, $Y_{\Delta \ell}=\sum_i Y_{\Delta \ell_i}$ can be calculated from
\begin{equation}
\frac{dY_{\Delta\ell}}{dx}=-\frac{1}{3}\Bigg(\frac{1-c}{c}\Bigg)\frac{dY_{\Delta q}}{dx}.
\end{equation}
If the initial asymmetry is instead generated after sphaleron freeze-out, then we set $c = 1$ and no asymmetry is transferred to the leptons. 

\begin{figure}[t]
\centering
\includegraphics[width=0.8\linewidth]{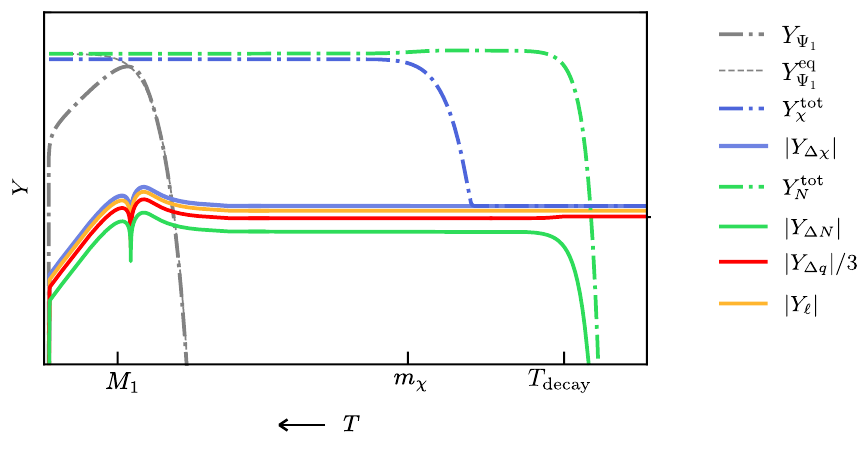}
\caption{Schematic evolution of the particle abundances and particle-antiparticle asymmetries as a function of the decreasing temperature of the Universe. The solid lines show the absolute values of the asymmetries in the dark matter scalar $\chi$ (blue), the Dirac fermion $N$ (green), quarks (red, divided by three), and leptons (orange). The blue and green lines show the total abundances of $\chi+\chi^*$ and $N+\bar N$, respectively. The grey dash-dotted and dashed lines indicate the abundance of the heavy Majorana fermion $\Psi_1$ and its equilibrium value.}
\label{fig:BE}
\end{figure}

The evolution of the various yields is schematically shown in Fig.~\ref{fig:BE}. The solid lines show the absolute value yields of the asymmetry between $\chi$ and $\chi^*$ (blue), $N$ and $\bar N$ (green), quark and antiquark divided by 3 (red), which corresponds to the baryon asymmetry in the visible sector, and lepton and antilepton (yellow). The dashed lines indicate the total yield of dark matter particles plus antiparticles (blue), and the total yield of $N$ and $\bar N$ (green). Finally, the dash-dotted grey line indicates the yields of the decaying Majorana fermion with $B=0$, $\Psi_1$, and the grey thin line indicates its equilibrium value. In this figure we assume that $\Psi_2$ is heavier than the reheating temperature of the Universe and is never present.

At very high temperatures, we assume that the abundance of $\Psi_1$ vanishes, while $\chi$ and $N$ are in thermal equilibrium with the Standard Model plasma. We also assume that all particle-antiparticle asymmetries initially vanish. As the Universe cools, $\Psi_1$ is thermally produced through scatterings involving $N$ and $\chi$. Its subsequent out-of-equilibrium decays generate an asymmetry between $\chi$ and $\chi^*$, together with a corresponding asymmetry between $N$ and $\bar N$. The latter is transferred to the quark sector through scatterings such as $N\bar d\rightarrow ud$, thereby generating a quark-antiquark asymmetry, which is partially converted into a lepton-antilepton asymmetry by electroweak sphalerons. At later times, $N$ and $\bar N$ decay into quarks, generating an additional contribution to the quark-antiquark asymmetry through decays such as $N\rightarrow udd$. At these temperatures, electroweak sphalerons are typically no longer in equilibrium, and the additional quark asymmetry is therefore not transferred to the lepton sector. Meanwhile, dark matter particles and antiparticles annihilate through $\chi\chi^*\rightarrow N\bar N$, depleting the symmetric component of the dark matter population and leaving an abundance dominated by $\chi$ particles.~\footnote{This requires $m_N\lesssim 2.7$ GeV~\cite{Ciscar-Monsalvatje:2023zkk}. However, the symmetric component of the dark matter population could also be depleted through annihilations into lighter hidden-sector particles. This possibility opens up a wider range of values for $m_N$, while leaving the mechanism of asymmetry generation qualitatively unchanged.}The total $B-L$ asymmetry stored in the visible sector, carried by quarks and leptons, compensates the asymmetry stored in the dark sector, carried by $\chi$, so that the total $B-L$ of the Universe remains zero today.

\begin{figure}[t]
\centering
\includegraphics[width=0.55\linewidth]{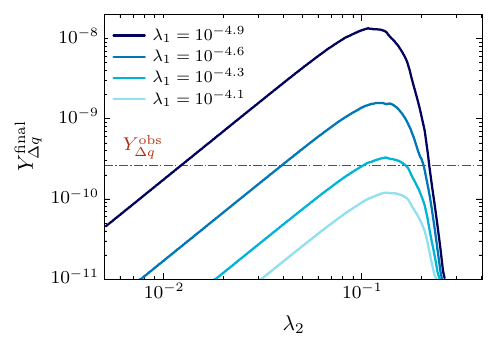}
\caption{Final quark-antiquark asymmetry $Y_{\Delta q}^{\mathrm{final}}$ as a function of $|\lambda_2|$ for $M_1=10^7\,\mathrm{GeV}$, $M_2=10^{10}\,\mathrm{GeV}$ and several values of $|\lambda_1|$. The horizontal line indicates the observed value.}
\label{fig:asym}
\end{figure}

Our numerical analysis of the Boltzmann equations shows that the observed quark-antiquark asymmetry can be reproduced for a range of model parameters. This is illustrated in Fig.~\ref{fig:asym}, which shows the predicted final quark-antiquark asymmetry as a function of $|\lambda_2|$, for different values of $|\lambda_1|$, assuming $M_1=10^7$ GeV, $M_2=10^{10}$ GeV, and a maximal relative phase between $\lambda_1$ and $\lambda_2$. We further assume, for simplicity, that $M_2$ is larger than the reheating temperature of the Universe, so that the asymmetry is generated exclusively by the out-of-equilibrium CP-violating decays of $\Psi_1$. As apparent from the figure, for fixed $M_1$, $M_2$ and $|\lambda_1|$, the final asymmetry initially increases with $|\lambda_2|$, reaches a maximum, and subsequently decreases due to the increasingly efficient washout induced by scatterings such as $\chi \chi \leftrightarrow \bar{N} \bar{N}$ and $\chi N \leftrightarrow \chi^\ast \bar{N}$.

\begin{figure}[t]
\centering
\includegraphics[width=0.9\linewidth]{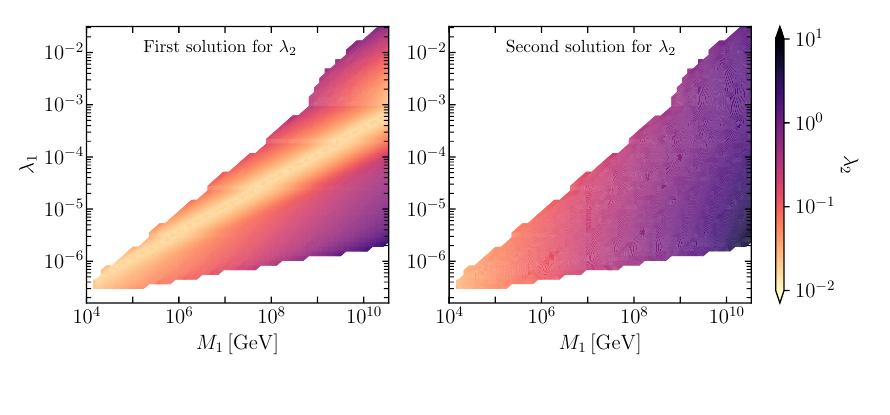}
\caption{Regions of the $(M_1,\lambda_1)$ parameter space yielding the observed asymmetry for $M_2=10^3 M_1$. The color scale indicates the required value of $\lambda_2$, with the left and right panels corresponding to the first and second solutions, respectively. White regions indicate parameters for which no solution exists.}
\label{fig:asym_space}
\end{figure}

Figure~\ref{fig:asym_space} shows the regions of the $(M_1,\lambda_1)$ parameter space where the observed asymmetry can be reproduced, assuming $M_2=10^3 M_1$. The color scale indicates the value of $\lambda_2$ required to generate the correct asymmetry. As discussed above, two solutions may exist for a given choice of $M_1$ and $\lambda_1$, corresponding to the two panels of the figure. The first solution occurs for smaller values of $\lambda_2$, where washout effects are relatively weak, while the second corresponds to larger values of $\lambda_2$, for which the enhancement of the CP asymmetry is compensated by stronger washout processes. The white regions correspond to parameters for which no value of $\lambda_2$ can reproduce the observed asymmetry, either because CP violation is insufficient or because washout processes are too efficient. We find that successful asymmetry generation is possible for $M_1\gtrsim 10^4\,{\rm GeV}$, with the allowed range of $\lambda_1$ becoming narrower as $M_1$ decreases. Nevertheless, a sizable region of parameter space remains compatible with the observed asymmetry.

\section{Renormalizable completion of the neutron portal}\label{sec:portal}

The effective neutron portal introduced in Eq.~\eqref{eq:LagNeutronPortal} can be generated by the exchange of a charged and colored heavy particle. For our analysis, we investigate as an example a complex scalar $\Phi$ transforming as a color triplet and an electroweak singlet, with electric charge $Q_\Phi=-1/3$ and baryon number $B_\Phi=-2/3$. Its renormalizable Yukawa interactions are
\begin{equation}
\mathcal{L}\supset
 y_{ud}\,\epsilon^{ijk}\Phi_i\overline{u_j^c}d_k
 +y_{Nd}\,\Phi_i^*\bar N d_i+\mathrm{h.c.},
\label{eq:Yukawa-Phi}
\end{equation}
where $u$ and $d$ denote right-handed quarks and color indices are shown explicitly. Both interactions conserve baryon number. The gauge quantum numbers and $B-L$ charge of $\Phi$ also permit leptoquark operators such as $\Phi^\dagger\overline{Q_L^c}i\sigma_2 L_L$, which conserve $B-L$ but violate $B$ and $L$ separately. Combined with the diquark coupling $y_{ud}$, such interactions can induce proton decay. We therefore impose perturbative baryon-number conservation as an additional selection rule on the renormalizable interactions, forbidding these leptoquark couplings. Electroweak sphalerons remain the Standard Model source of anomalous baryon-number violation. At energies below the mediator mass $M_\Phi$, integrating out $\Phi$ generates the neutron portal with the matching relation
\begin{equation}
\Lambda_n=\frac{M_\Phi}{\sqrt{|y_{ud}y_{Nd}|}}\,.
\label{eq:matching}
\end{equation}

The decays of long-lived particles into Standard Model states can modify the predictions of Big Bang nucleosynthesis~\cite{Kawasaki:2017bqm}. As discussed in ~\cite{Ciscar-Monsalvatje:2023zkk}, we conservatively require the unstable fermion $N$ to decay before $t\simeq 0.1\,{\rm s}$. This translates into the approximate upper bound $\Lambda_n\lesssim 5.0\times10^4\,\mathrm{GeV}\,(m_N/\mathrm{GeV})^{5/4}$, which in turn leads to 
\begin{equation}
|y_{ud}y_{Nd}|\gtrsim 1.9\times10^{-4}\left(\frac{M_\Phi}{700\,\mathrm{GeV}}\right)^2\left(\frac{\mathrm{GeV}}{m_N}\right)^{5/2}.
\label{eq:phi-product-bound}
\end{equation}

Collider experiments offer the possibility of probing the production of invisible particles through the neutron portal (see, {\it e.g.}, \cite{Ciscar-Monsalvatje:2023zkk,Davoudiasl:2010am,Dutta:2014kia,Hiller:2026osz}). Furthermore, if the mediator $\Phi$ is kinematically accessible, collider searches can probe its mass and Yukawa couplings to quarks independently. In particular, the mediator can be pair-produced in proton-proton collisions through QCD interactions, with gluon fusion and quark-antiquark annihilation as the leading production mechanisms. At leading order its rate is fixed mainly by the mediator mass and the strong coupling, independently of $y_{ud}$ and $y_{Nd}$. Consequently, pair production provides a relatively model-independent way to search for the colored scalar, although the observable final state still depends on its decay branching fractions. The mediator has two decay modes, $\Phi\to\bar u\bar d$ and $\Phi\to\bar N d$, together with their charge-conjugate processes. Neglecting the final-state masses, the corresponding branching fractions are approximately
\begin{equation}
\mathrm{Br}(\Phi\to jj)=
\frac{2|y_{ud}|^2}{2|y_{ud}|^2+|y_{Nd}|^2},\qquad
\mathrm{Br}(\Phi\to \bar N d)=
\frac{|y_{Nd}|^2}{2|y_{ud}|^2+|y_{Nd}|^2}\,.
\label{eq:br}
\end{equation}
The total width is correspondingly of order $\Gamma_\Phi\simeq(2|y_{ud}|^2+|y_{Nd}|^2)M_\Phi/(16\pi)$. For the coupling range motivated by Eq.~\eqref{eq:phi-product-bound}, the mediator decays promptly on detector scales. This does not imply that $N$ also decays promptly: its decay is suppressed by the neutron-portal scale and its lifetime depends strongly on $m_N$. We will therefore distinguish between prompt decays of $\Phi$ and the possibility that $N$ escapes the detector, giving rise to missing transverse momentum.

There are three relevant possibilities. If $|y_{ud}|\gg|y_{Nd}|$, both mediators decay into quark pairs and the final state contains four jets, with two dijet combinations reconstructing the same resonance mass. If $|y_{Nd}|\gg|y_{ud}|$, both mediators preferentially decay into $\bar Nd$, producing two jets and missing transverse momentum when the fermions $N$ and $\bar N$ leave the detector. When the couplings are comparable, one mediator can decay hadronically while the other decays into $\bar N d$, resulting in three jets and missing transverse momentum. Writing $B_{jj}=\mathrm{Br}(\Phi\to jj)$ and $B_{Nj}=\mathrm{Br}(\Phi\to \bar Nd)$, the relative weights of these channels are $B_{jj}^2$, $B_{Nj}^2$, and $2B_{jj}B_{Nj}$, respectively. Thus, even though the QCD production rate is insensitive to the Yukawa couplings, the collider reach is not.

The pair-production channels can be constrained by searches for paired dijet resonances and for jets accompanied by missing transverse momentum. In the limit $B_{jj}\simeq1$, ATLAS and CMS searches exclude mediator masses below approximately $1.25\,\mathrm{TeV}$ \cite{atlas4jet2013,atlas4jet2018,cmspairdijet2022}. This value corresponds to the leading-order production cross sections and experimental analyses adopted in that study. If instead $B_{Nj}\simeq1$ and $N$ is invisible on detector scales, searches for jets plus missing transverse momentum yield a weaker benchmark lower bound around $700\,\mathrm{GeV}$ \cite{cmsjets2018}. Neither mass limit should be applied without accounting for the appropriate branching fraction and the lifetime of $N$. In particular, a mixed branching pattern dilutes both of the limiting signatures and can make the three-jet-plus-missing-momentum channel relevant.

In addition to QCD pair production, the coupling $y_{ud}$ permits resonant single production of $\Phi$ from quarks in the proton, as is characteristic of colored scalar resonances with diquark couplings~\cite{Han:2010rf}. Once produced, the scalar can decay into two jets or into $\bar Nd$. The corresponding event rates are controlled by the production cross section multiplied by $B_{jj}$ or $B_{Nj}$, respectively. Unlike pair production, single production can thus be enhanced by a large quark Yukawa coupling, but the resulting constraints are more sensitive to the individual couplings and to the quark parton distribution functions.

\begin{figure}[t]
\centering
\begin{subfigure}[b]{0.49\linewidth}
    \centering
    \includegraphics[width=\linewidth]{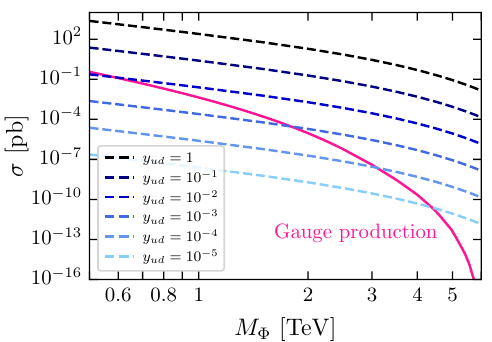}
    \caption{}
    \label{fig:collider_rates}
\end{subfigure}
\hfill
\begin{subfigure}[b]{0.46\linewidth}
    \centering
    \includegraphics[width=\linewidth]{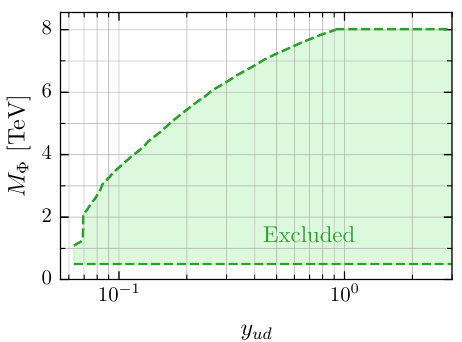}
    \caption{}
    \label{fig:collider_limits}
\end{subfigure}
\caption{Collider phenomenology of the colored scalar $\Phi$: (a) leading-order production cross sections as functions of $M_\Phi$ for QCD pair production and resonant Yukawa production; (b) exclusions from resonant dijet searches in the $(y_{ud},M_\Phi)$ plane, assuming a predominantly hadronic decay.}
\label{fig:collider}
\end{figure}

We have calculated the production cross sections at leading order using \textsc{MadGraph5\allowbreak\_aMC@NLO}, with model files constructed using \textsc{FeynRules} and the UFO interface \cite{alwall2014,alloul2014,degrande2012}. Figure~\ref{fig:collider_rates} compares QCD pair production with resonant single production for several choices of $y_{ud}$. The QCD rate falls rapidly as $M_\Phi$ increases, while the single-production rate can exceed it for sufficiently large $y_{ud}$. The crossover depends on the mediator mass and on the chosen coupling; there is therefore no single production mechanism that dominates throughout the parameter space.

When $B_{jj}$ is close to unity, resonant single production leads to a dijet peak at an invariant mass near $M_\Phi$. Searches for narrow dijet resonances by ATLAS and CMS then constrain the $(M_\Phi,y_{ud})$ plane. The exclusions using the corresponding experimental results \cite{atlasdijet2018,cmsdijet2018}, are shown in Fig.~\ref{fig:collider_limits}. Their interpretation is conditional on a predominantly hadronic branching fraction: for a smaller $B_{jj}$, the predicted dijet rate is reduced, and the same exclusion cannot be directly applied. The neutron-portal matching condition also involves $y_{Nd}$, which must be included when assessing whether an experimentally allowed point satisfies the cosmological requirement.

If $B_{Nj}$ dominates, resonant production instead gives a jet recoiling against an invisible $N$, resulting in a monojet-like signature with missing transverse momentum. This channel is of particular interest because it probes a different combination of couplings from the dijet searches and can remain relevant when the hadronic branching fraction is suppressed. Its interpretation, however, depends on whether $N$ is sufficiently long-lived to escape the detector; otherwise displaced or prompt hadronic decays of $N$ may lead to different topologies. 

\section{Conclusions}
\label{sec:conclusions}

We have presented a framework in which the observed quark-antiquark asymmetry of the Universe is generated without introducing baryon-number-violating interactions beyond those already present in the Standard Model. The mechanism relies on the CP-violating, out-of-equilibrium decays of heavy Majorana fermions, which generate opposite particle-antiparticle asymmetries in a complex scalar and a Dirac fermion. The conservation of $B-L$ and the Lorentz invariance guarantees that the complex scalar is absolutely stable. Meanwhile, the asymmetry carried by the Dirac fermion is  transferred to the visible sector through neutron portal interactions, while the compensating asymmetry remains stored in the dark matter component. In this way, the observed quark-antiquark asymmetry can arise in a Universe with vanishing total $B-L$.

We have investigated the generation and evolution of the asymmetries by solving the corresponding Boltzmann equations, including the relevant scattering, decay and washout processes. We find that the observed asymmetry can be reproduced in a sizable region of parameter space. We have also presented a renormalizable realization of the neutron portal involving a colored scalar mediator. This particle can be produced at hadron colliders, either in pairs through strong interactions or singly through its Yukawa couplings to quarks. Depending on its branching fractions and on the lifetime of the unstable dark fermion, the model predicts signatures involving multiple jets, possibly accompanied by missing transverse momentum. Existing collider searches constrain parts of the parameter space, while complementary searches could further test this scenario.

\section*{Acknowledgements}
We are grateful to Bj\"orn Garbrecht and especially to Martina Sabová for valuable comments on the generation of the CP asymmetry. This work was supported by the Collaborative Research Center SFB1258 and by the Deutsche Forschungsgemeinschaft (DFG, German Research Foundation) under Germany’s Excellence Strategy - EXC-2094 - 390783311.

\printbibliography

\end{document}